\documentclass[preprint,notitlepage,aps,prc,superscriptaddress,amsmath,amssymb,floatfix]{revtex4-2}
\usepackage[T1]{fontenc}
\usepackage{lmodern,graphicx,bm,booktabs,array}
\usepackage{hyperref}

\hypersetup{pdftitle={Self-consistent ferromagnetism and the hyperon puzzle},pdfauthor={Wazha German, J. P. W. Diener, Tumisang Mello, Gregory Hillhouse}}

\newcommand{\eps}{\varepsilon}
\newcommand{\fig}[3]{%
  \begin{figure}[tbp]
    \centering
    \includegraphics[width=.96\linewidth,height=.70\textheight,keepaspectratio]{#1}%
    \caption{#2}\label{#3}
  \end{figure}%
}

\begin{document}
\title{Self-consistent ferromagnetism and the hyperon puzzle in relativistic mean-field matter}
\author{Wazha German}
\author{J.~P.~W. Diener}
\author{Tumisang Mello}
\author{Gregory Hillhouse}
\affiliation{Department of Physics and Astronomy,\\ Botswana International University of Science and Technology, Palapye, Botswana}

\begin{abstract}
The possibility of resolving the hyperon puzzle through self-consistent ferromagnetism in neutron-star matter is investigated within a relativistic mean-field framework. Cold, charge-neutral, $\beta$-equilibrated matter containing the full baryon octet is considered for five interactions: NL3, FSUGold, FSU2, FSU2R and FSU2H. The equilibrium magnetic field is determined by minimising the total energy of matter and field, with enhancement of the baryon magnetic moments treated as a phenomenological control parameter. At ferromagnetic equilibrium ($H=0$), the bulk pressure is isotropic. Magnetisation reduces the $\Lambda$ fraction and favours negatively charged hyperons. Although the pressure can increase locally, this does not restore the stellar support lost through the appearance of hyperons. In FSU2R, hyperons reduce the maximum mass from $2.05$ to $1.77\,M_\odot$, while ferromagnetism with a twentyfold enhancement of the baryon magnetic moments lowers it further to $1.73\,M_\odot$. This contrasts with the increase to $1.88\,M_\odot$ previously reported for a prescribed magnetic field. None of the tested enhancement prescriptions, including enhancement restricted to nucleons, restores two-solar-mass support in FSU2 or FSU2R. Self-consistent ferromagnetism therefore does not solve the hyperon puzzle within the no-sea relativistic mean-field models considered.
\end{abstract}
\maketitle

\section{Introduction}\label{sec:intro}

The composition of matter at several times the nuclear saturation density $n_0$ remains uncertain. New particle species can soften the equation of state (EoS) at high density, meaning that the matter exerts less pressure at a given energy density and provides less support against gravitational collapse. Hyperons---baryons that contain one or more strange quarks---are the most studied example, since they become energetically favourable at a few times $n_0$ \cite{Glendenning1985}. At zero temperature, weak interactions convert a nucleon into a hyperon once the available chemical potential reaches the energy needed to add the new species: the neutron chemical potential $\mu_n$ for a neutral $\Lambda$, and $\mu_n+\mu_e$ for a negatively charged hyperon, with $\mu_e$ the electron chemical potential. Once a hyperon species is populated, some baryons occupy low-momentum states in its Fermi sea instead of high-momentum nucleon states, and in many models the pressure at a given energy density falls.

Pulsar timing has found a neutron star with a mass near two solar masses, PSR J0740+6620 \cite{Fonseca}, which requires a stiff EoS at high density. When hyperons are included, the predicted maximum mass in many models falls below this value. This discrepancy is known as the \emph{hyperon puzzle} \cite{TolosFabbietti2020,Burgio2021}. The mass constraint does not by itself fix which particles occupy the core; it tests whether a proposed composition, with its interactions, supplies enough pressure. Char et al.\ \cite{Char2026} illustrate the distinction for $\Lambda$ hyperons: adding them lowered the maximum mass in every model examined, while the radius at intermediate masses could even increase. We therefore measure the hyperon-induced loss directly from the zero-field maximum mass of each interaction.

Solutions proposed in the literature, reviewed in Refs.~\cite{TolosFabbietti2020,Burgio2021}, share one feature: each adds pressure at high density. They fall broadly into three groups. First, additional repulsion in the strange sector, for example through the vector-meson couplings of the hyperons \cite{Weissenborn2012b}, raises the cost of adding a hyperon and can increase the pressure after hyperons appear. Second, the nucleonic EoS itself can be stiffened; the FSU2H interaction does this above twice the saturation density, so that hyperonic stars still reach two solar masses \cite{Tolos}. Third, a transition to quark matter at high density can support large masses \cite{Bonanno2012,Masuda2013}. Adding further hadronic species does not help in general, since $\Delta$ isobars cause a related difficulty \cite{Drago2014}.

Strong magnetic fields offer a further possibility. Their effect has been studied in crustal matter \cite{LaiShapiro1991}, nucleonic matter \cite{Broderick}, hyperonic matter \cite{Broderick2002,Ryu} and hybrid stars \cite{Dexheimer2012}, and changes in the hyperon populations and stellar masses have been reported \cite{Rather,Tolos}. In particular, Tolos et al.\ \cite{Tolos} found that a prescribed field raises the hyperonic maximum mass of FSU2R from $1.77$ to $1.88\,M_\odot$. In these studies, however, the field is an input. It enters at the particle level, where orbital motion is quantised for charged species and the magnetic moments split the two spin states, and at the stellar level, where it contributes a stress whose size depends on the assumed field geometry. A mass increase along a sequence with a prescribed field therefore does not show how much of that increase would remain if the matter had to sustain the field itself.

Our earlier FSU2H calculation compared a constant imposed field with a field prescribed as a function of baryon density, $B(n_B)$ \cite{German2026}. A constant field acts at full strength even in the lower-density layers that help set the radius. A profile that reaches the same strength only in the core acts on a different part of the star. A shift towards larger radii in such a calculation therefore depends on where the field is imposed; it does not establish that the matter can generate that field or recover the mass lost to hyperons. Here we determine the field separately at each density from the energy of the matter and field together.

A ferromagnet provides a way to test this possibility. In a paramagnet or diamagnet the magnetisation $M$ responds to an applied field $H$, produced by free currents, and vanishes when $H$ vanishes. In a ferromagnet $M$ can remain finite at $H=0$, so that the magnetic field $B=H+M$ (Heaviside--Lorentz units) is generated entirely by the spin polarisation of the matter. Diener and Scholtz \cite{Diener2020} formulated this condition for cold, charge-neutral, $\beta$-equilibrated matter. At $H=0$ the derivative of the energy density with respect to $B$ at fixed density vanishes; this is a self-consistency equation for $M=B$, while the preferred solution minimises the total energy density at fixed baryon density. A non-trivial solution exists only if polarising the matter lowers its energy by more than the field energy $B^2/2$ that the polarisation costs. The field and the EoS are therefore determined together. Moreover, since the difference between the transverse and longitudinal pressures is $BH$, the pressure of a homogeneous ferromagnet is isotropic, whereas that of an externally magnetised gas is not \cite{Diener2020}.

Whether dense matter can be ferromagnetic has been debated since the late 1960s; the early calculations, which found a spin-polarised state likely, did not include the contribution of the field to the EoS (see Ref.~\cite{Diener2020} and references therein). More recent many-body calculations do not support a transition for realistic moments. Quantum Monte Carlo (QMC) calculations find a reduced spin susceptibility of neutron matter \cite{Fantoni2001}, and Brueckner--Hartree--Fock (BHF) calculations find no ferromagnetic transition \cite{VidanaPollsRamos2002}. It has also been argued that stars with a large spin-polarised core conflict with the gravitational-wave event GW170817 \cite{Tews2020}, although that analysis did not include the magnetic field produced by the polarisation.

For this reason Ref.~\cite{Diener2020} investigated the ferromagnetic state phenomenologically, by varying the strength of the coupling between the baryon anomalous magnetic moments (AMMs) and the field. The rationale is that baryons are composite: in dense matter their internal dynamics, and hence their dipole moments, may differ from those in vacuum, as the variation of the measured magnetic moments of copper isotopes with neutron number suggests \cite{Diener2020}. For nucleons and leptons in the relativistic mean-field (RMF) framework, a ferromagnetic state required the nucleon AMM couplings to be increased by a factor of 30 to 40 in the convention of that study---$\xi\approx15$--$20$ in ours (Sec.~\ref{sec:coupling})---and produced fields of order $10^{17}$~G. Two further findings motivate the present work. First, the required enhancement fell as the EoS softened, which suggested that additional species such as hyperons might lower it further. Second, for interacting matter the EoS of the ferromagnetic state was barely distinguishable from that of unmagnetised matter. Whether this remains true once hyperons, and the mass they remove, are included is the question we address here.

Enhanced moments also raise a question of consistency. RMF calculations of magnetised matter use the no-sea approximation, which omits the field-dependent energy of the Dirac sea. For the measured neutron moment, Diener and Scholtz \cite{DienerVac2020} showed that this one-loop vacuum contribution can be fixed unambiguously despite the non-renormalisable AMM coupling, and that it is negligible. Their argument rests on the smallness of the moment, so we re-examine it at the enhancements used here (Sec.~\ref{sec:vac}).

We adopt the approach of Ref.~\cite{Diener2020}---a field sustained at $H=0$, with the moment enhancement $\xi$ as a control parameter and the field calculated---and extend it from nucleons to the full baryon octet. We treat $\xi$ as a free parameter, not as a prediction of the in-medium moment, so the question is conditional: \emph{if a self-consistent ferromagnetic state exists in hyperonic matter, does it restore the two-solar-mass support that hyperons remove?} An energy gain alone does not answer this. Allowing a field can only lower the energy, but the pressure at fixed baryon density can rise or fall, because it depends on how the energy gain per baryon changes with density (Sec.~\ref{sec:method}); the maximum mass depends, in turn, on the pressure at every energy density in the star.

We compute cold, charge-neutral, $\beta$-equilibrated matter containing the full baryon octet, electrons and muons, for five RMF interactions: NL3, FSUGold, FSU2, FSU2R and FSU2H \cite{NL3,FSU,FSU2,Tolos}. For each we compare nucleonic matter at zero field, hyperonic matter at zero field, and hyperonic matter in its preferred magnetic state; the first two give the loss caused by hyperons and the third the change caused by the field. The interactions play different roles. FSU2 and FSU2R support two solar masses with nucleons but not with hyperons, so they provide the test of restoration; we note that FSU2R is a refit of FSU2, so this test rests on a single family of interactions. FSU2H already supports two solar masses with hyperons \cite{Tolos}, so for it we ask only whether the field matters. NL3 and FSUGold serve as stiff and soft references. We take $\xi=20$ as the reference enhancement and scan $\xi=17.5$--$25$. In FSU2, FSU2R and FSU2H we also enhance only the nucleon or only the hyperon moments, and we vary the hyperon vector couplings to compare the magnetic effect with the uncertainty in hyperon repulsion.

Section~\ref{sec:model} defines the model, the magnetic thermodynamics and the vacuum contribution. Section~\ref{sec:method} sets out the comparison and the numerical method, Sec.~\ref{sec:results} presents the results, and Sec.~\ref{sec:discussion} discusses them, including the comparison with prescribed fields and the limitations of the work. Section~\ref{sec:conclusions} concludes.

\section{Model and magnetic thermodynamics}\label{sec:model}
\subsection{Particle content and interactions}
We describe the strong interaction in the RMF approximation \cite{Serot}, at zero temperature with freely escaping neutrinos. We use natural units $\hbar=c=1$ and Heaviside--Lorentz electromagnetic units throughout. The baryons are
\begin{equation}
\mathcal B=\{n,p,\Lambda,\Sigma^+,\Sigma^0,\Sigma^-,\Xi^0,\Xi^-\},
\end{equation}
and the leptons are electrons and muons. $Q_b$ denotes the baryon charge in proton-charge units and $q_b=eQ_b$ its electromagnetic charge.

The effective mass and vector potential of baryon $b$ are
\begin{equation}
m_b^*=m_b-g_{\sigma b}\sigma,\qquad
V_b=g_{\omega b}\omega+g_{\rho b}I_{3b}\rho+g_{\phi b}\phi,
\end{equation}
where $m_b$ is the vacuum mass, $\sigma$, $\omega$, $\rho$ and $\phi$ are the mean meson fields, $g_{ib}$ is the coupling of meson $i$ to baryon $b$, and $I_{3b}$ is the third component of the baryon isospin. As in Ref.~\cite{Tolos}, the model contains the $\sigma$, $\omega$, $\rho$ and $\phi$ mesons and omits $\sigma^*$. The meson equations are
\begin{subequations}
\begin{align}
m_\sigma^2\sigma+\frac{\kappa}{2}g_\sigma^3\sigma^2+\frac{\lambda}{6}g_\sigma^4\sigma^3&=\sum_b g_{\sigma b}n_b^s,\\
m_\omega^2\omega+\frac{\zeta}{6}g_\omega^4\omega^3+2\Lambda_vg_\rho^2g_\omega^2\rho^2\omega&=\sum_b g_{\omega b}n_b,\\
m_\rho^2\rho+2\Lambda_vg_\rho^2g_\omega^2\omega^2\rho&=\sum_b g_{\rho b}I_{3b}n_b,\\
m_\phi^2\phi&=\sum_b g_{\phi b}n_b,
\end{align}
\end{subequations}
where $m_i$ are the meson masses, $g_\sigma$, $g_\omega$ and $g_\rho$ are the nucleon couplings, $\kappa$ and $\lambda$ are the cubic and quartic scalar self-couplings, $\zeta$ is the $\omega$ self-coupling, $\Lambda_v$ is the $\omega$--$\rho$ mixing coupling, and $n_b$ and $n_b^s$ are the vector and scalar densities of baryon $b$. Magnetic effects enter only through these source densities; no new meson interaction is introduced.

The parameters of all five interactions are taken from Table~I of Ref.~\cite{Tolos}. FSU2R is a refit of FSU2 with a softer symmetry energy, and FSU2H is a further refit of FSU2R with a weaker $\omega$ self-interaction, which stiffens the EoS above twice the saturation density \cite{Tolos}. The vector hyperon couplings follow the symmetry-based prescription of Ref.~\cite{Tolos}, with the $\Lambda$--$\phi$ coupling reduced by 20\%. Tolos et al.\ chose this reduction to reproduce the $\Lambda\Lambda$ bond energy of $0.67$~MeV inferred from the Nagara event, using $\Lambda$ matter at $n_\Lambda\simeq n_0/5$ \cite{Tolos}. For FSU2H the scalar hyperon couplings are the published ratios $R_{\sigma\Lambda}=0.6113$, $R_{\sigma\Sigma}=0.4665$ and $R_{\sigma\Xi}=0.3157$ \cite{Tolos}. For the other four interactions we fix them by the hyperon potentials in symmetric nuclear matter at saturation,
\begin{equation}
U_\Lambda^{(N)}=-28~\mathrm{MeV},\quad U_\Sigma^{(N)}=30~\mathrm{MeV},\quad U_\Xi^{(N)}=-18~\mathrm{MeV},
\end{equation}
through
\begin{equation}
g_{\sigma Y}=\frac{g_{\omega Y}\omega_0-U_Y^{(N)}}{\sigma_0},
\end{equation}
where $\sigma_0$ and $\omega_0$ are the saturation fields of the interaction in question. All five interactions thus contain the same particles, but the scalar hyperon couplings of FSU2H are fixed differently from those of the other four.

Weak equilibrium, charge neutrality and baryon conservation require
\begin{align}
\mu_b&=\mu_n-Q_b\mu_e, & \mu_\mu&=\mu_e,\\
\sum_bQ_bn_b-n_e-n_\mu&=0, & \sum_bn_b&=n_B,
\end{align}
where $\mu_b$ and $\mu_\mu$ are the baryon and muon chemical potentials, $n_e$ and $n_\mu$ are the lepton densities, and $n_B$ is the baryon density. The particle populations are solved together with the mean fields.

\subsection{Spectra and magnetic coupling}\label{sec:coupling}
With $B\geq0$ along $z$, the neutral-baryon spectrum is \cite{Broderick2002,Diener2020}
\begin{equation}
E_b=V_b+\sqrt{k_z^2+\left(\sqrt{k_\perp^2+m_b^{*2}}+s\,g_bB\right)^2},\qquad s=\pm1,
\end{equation}
where $k_z$ and $k_\perp$ are the momentum components parallel and perpendicular to the field and $s$ labels the spin projection. (We write $s$ rather than the customary $\lambda$, which here denotes the quartic scalar coupling.) For charged baryons,
\begin{equation}
E_{b,\nu,s}=V_b+\sqrt{k_z^2+\left(\sqrt{m_b^{*2}+2|q_bB|\nu}+s\,g_bB\right)^2},
\end{equation}
where $\nu=n'+1/2-s\operatorname{sgn}(q_b)/2$ and $n'=0,1,\ldots$ labels the Landau levels; the degeneracy per unit transverse area is $|q_b B|/(2\pi)$. Only levels with a real Fermi momentum are occupied. Leptons are minimally coupled,
\begin{equation}
E_{l,\nu}=\sqrt{k_z^2+m_l^2+2|q_lB|\nu},\qquad d_\nu=2-\delta_{\nu0},
\end{equation}
where $m_l$ and $q_l$ are the lepton mass and charge and $d_\nu$ is the spin degeneracy of level $\nu$. As in Ref.~\cite{Diener2020}, we neglect the lepton anomalous moments.

The orbital (Dirac) moment of a charged baryon is carried by the Landau levels, so $g_b$ describes the remainder of the moment:
\begin{equation}
g_b=\mu_N\left(Q_b\frac{m_N}{m_b}-\xi\,\widetilde\mu_b\right),\qquad \mu_N=\frac{e}{2m_N},
\label{eq:coupling}
\end{equation}
where $\mu_N$ is the nuclear magneton, $m_N$ the nucleon mass, $\widetilde\mu_b$ the measured magnetic moment in nuclear magnetons \cite{PDG}, and $\xi$ the enhancement; $\xi=1$ gives the measured moments. Reference~\cite{Diener2020} labels the enhancement by $x$, with $g_n=x(1.913/2)\mu_N$ and $g_p=-(2.793x-2)\mu_N/2$; for the spectrum above this corresponds to $\xi=x/2$. A diagonal $\Sigma^0$ moment has not been measured, so we use the isospin estimate $\widetilde\mu_{\Sigma^0}=(\widetilde\mu_{\Sigma^+}+\widetilde\mu_{\Sigma^-})/2=0.649$. The same $\xi$ is given to all baryons, except in tests where only the nucleons ($\xi_N$) or only the hyperons ($\xi_Y$) are enhanced and the rest keep $\xi=1$.

\subsection{Equilibrium field and pressure}\label{sec:P}
Following Ref.~\cite{Diener2020}, the total energy density includes the field contribution,
\begin{equation}
\eps(n_B,B)=\eps_m(n_B,B)+\frac{B^2}{2},
\end{equation}
where $\eps_m$ is the energy density of the matter. At fixed $n_B$ and trial $B$ the magnetisation and $H$ follow from \cite{Blandford1982,Diener2020}
\begin{equation}
M=-\left.\frac{\partial\eps_m}{\partial B}\right|_{n_B},\qquad
\left.\frac{\partial\eps}{\partial B}\right|_{n_B}=B-M=H.
\end{equation}
At fixed $\xi$ the preferred homogeneous state minimises $\eps(n_B,B)$ over $B$, including $B=0$. At a finite-field minimum $H=0$, so $M=B$: the field is sustained entirely by the matter.

We use the scalar thermodynamic pressure of matter and field,
\begin{equation}
P=-\Omega_m-\frac{B^2}{2},
\end{equation}
where $\Omega_m$ is the matter grand potential per unit volume. Including the field stress gives $P_\parallel=-\Omega_m-B^2/2$ and $P_\perp=-\Omega_m-MB+B^2/2$ \cite{Diener2020}. Their difference is $BH$, so the pressure is isotropic in a homogeneous equilibrium state at $H=0$. This bulk result does not specify the stress at an interface or the field geometry of a star.

\subsection{Vacuum contribution}\label{sec:vac}
We evaluate $\Omega_m$ in the no-sea approximation, omitting the field-dependent energy of the filled negative-energy states. For a neutral fermion in a constant field, the one-loop vacuum contribution can nevertheless be fixed unambiguously: its fifth derivative with respect to the field is finite, and the remaining integration constants follow from decoupling in the limit of infinite fermion mass \cite{DienerVac2020}. For a neutral baryon in uniform scalar and magnetic fields, write
\begin{equation}
 \Omega_{{\rm vac},b}=m_b^{*4} f_0(x_b),\qquad x_b=|g_b|B/m_b^* .
\end{equation}
On the real subcritical branch, $0\le x_b<1$, the one-loop function of Ref.~\cite{DienerVac2020} has the form $f_0(x)=-x^6 c(x)/(240\pi^2)$, with $1\le c(x)<1.29$. This gives a dimensionless estimate relative to the field energy. Summing the neutral-particle expression over the octet, with the actual species couplings, gives the diagnostic
\begin{equation}
 D=\frac{2(1.29)}{240\pi^2}\sum_b(g_b m_b^*)^2x_b^4 .
 \label{eq:vacbound}
\end{equation}
For neutral species their terms bound the one-loop contribution relative to $B^2/2$. Applying this expression to charged species omits orbital coupling in the vacuum. We therefore report $L=\max_b |q_bB|/m_b^{*2}$ separately; $D$ does not bound the full charged vacuum.

\begin{table}[tbp]
\caption{Vacuum diagnostics across the 35 matter sequences on the common grid (excluding the separate FSUGold extension). Columns give the largest $x_b$, largest $L$, largest $D$ on states with \emph{all} $x_b<1$, and the number of finite-field states for which at least one $x_b\ge1$. The three maxima need not occur at the same density or enhancement.}
\label{tab:vac}\begin{ruledtabular}\begin{tabular}{lrrrr}
Interaction & $\max x_b$ & $\max L$ & $\max D$ (subcritical) & Count \\
NL3 & 0.471 & 0.089 & 0.00019 & 0 \\
FSUGold & 1.336 & 0.189 & 0.00714 & 23 \\
FSU2 & 1.947 & 0.847 & 0.01332 & 265 \\
FSU2R & 1.971 & 0.830 & 0.01333 & 264 \\
FSU2H & 5.540 & 6.925 & 0.01052 & 182 \\
\end{tabular}\end{ruledtabular}\end{table}

Table~\ref{tab:vac} includes unoccupied as well as occupied baryon species in the diagnostic. At the reference enhancement, the first sampled densities with $\max_b x_b\ge1$ are $5.8n_0$ for FSUGold, $5.0n_0$ for FSU2 and FSU2R, and $4.5n_0$ for FSU2H. No NL3 point crosses this threshold. For comparison, the magnetic maximum-mass stars in FSU2, FSU2R and FSU2H have central densities of $6.73n_0$, $6.96n_0$ and $5.84n_0$, respectively. All three stars sample matter outside the range of the estimate. The reported masses are predictions of the no-sea functional; this calculation does not establish their stability when the vacuum response is included.

\section{Methodology}\label{sec:method}

The following procedure quantifies the stellar mass lost through the appearance of hyperons and the extent to which ferromagnetism recovers that loss. The pressure response is compared at fixed baryon density, and the resulting equations of state are used to calculate stellar sequences. The numerical checks used to assess these calculations are also described.

\subsection{Mass recovery and pressure comparison}
For each interaction we compare three kinds of matter: nucleonic matter at zero field, $(N,0)$; hyperonic matter at zero field, $(Y,0)$; and hyperonic matter with its self-generated field, $(Y,F)$. At each baryon density, $(Y,F)$ takes the field that gives the lowest total energy (Sec.~\ref{sec:P}). Since $B=0$ is among the choices, $(Y,F)$ equals $(Y,0)$ wherever no field lowers the energy.

We characterise the effect on the maximum stellar mass by the mass lost to hyperons, the change caused by the field, and the percentage of the lost mass that the field recovers,
\begin{subequations}
\begin{align}
\Delta M_Y&=M_{\max}^{N,0}-M_{\max}^{Y,0},\\
\Delta M_F&=M_{\max}^{Y,F}-M_{\max}^{Y,0},\\
\mathcal R_M&=100\,\frac{\Delta M_F}{\Delta M_Y}\ \text{(percent)},
\end{align}
\end{subequations}
where $M_{\max}$ is the maximum gravitational mass of the indicated sequence. A negative $\mathcal R_M$ means the field increases the loss; full recovery, $\mathcal R_M=100\%$, restores the nucleonic maximum, which need not be $2\,M_\odot$.

The pressure of each hyperonic matter follows from $P=n_B\mu_n-\eps=n_B^2\,d(\eps/n_B)/dn_B$. The pressure difference between $(Y,F)$ and $(Y,0)$ at the same density is then
\begin{equation}
\Delta P=n_B^2\frac{d}{dn_B}\left(\frac{\Delta\eps}{n_B}\right),\qquad
\Delta\eps=\eps_{Y,F}-\eps_{Y,0}.
\label{eq:dp}
\end{equation}
Because the field sits at the energy minimum, its own change with density does not contribute. The field can only lower the energy, $\Delta\eps\le0$, but the sign of $\Delta P$ depends on how $\Delta\eps/n_B$ changes with density. A lower energy therefore does not imply a lower or higher pressure. Nor does the pressure at equal density decide the maximum mass, which depends on the pressure at every energy density in the star. We therefore carry the comparison through to the stars themselves.

\subsection{From matter to stars}\label{sec:crust}
At each density we solve charge neutrality, weak equilibrium and the meson equations at zero field and at a set of trial fields, compare the total energies, refine the lowest sampled minimum, and keep the zero-field state if it has lower energy. In a species-selective calculation, moments outside the enhanced group keep their vacuum values. The four enhancement values sample the response; they do not locate the onset.

The core grid begins at $0.6n_0$ and extends to $8n_0$ in steps of $0.1n_0$ wherever the zero-field equations can be continued. Continuation stops if the solution fails or if the nucleon effective mass falls below one percent of its vacuum value; these are numerical limits, not physical ones. For NL3 the last zero-field core solution is at $5.3n_0$, with $m_N^*=4.56$~MeV, below the continuation threshold of $9.39$~MeV. Its magnetic sequence uses the same density grid. For FSUGold the common grid ends at $8n_0$ while the magnetic mass is still increasing. Neither sequence was stopped by a test on $x_b$. Following Ref.~\cite{Tolos}, we use the tabulated Barcelona--Catania--Paris--Madrid (BCPM) crust \cite{Sharma}, joined to the first core point at or above $0.12~\mathrm{fm}^{-3}$ whose pressure and energy density exceed those at the top of the crust, with $\log P$ interpolated in $\log\eps$. This gives a continuous pressure but does not enforce chemical equilibrium across the join. Each magnetic sequence and its zero-field reference use the same joining density.

We integrate the spherical Tolman--Oppenheimer--Volkoff (TOV) equations \cite{Tolman,OV} for each $P(\eps)$, after checking that the interpolant is increasing and causal, and refine the mass peak in central pressure. A sequence that ends while the mass is still increasing establishes a mass reached by that model but not a maximum; only interior peaks enter $\Delta M_F$ and $\mathcal R_M$.

\subsection{Numerical checks}
The nucleonic maximum masses reproduce the five values of Ref.~\cite{Tolos} to its quoted precision. For FSU2R we repeated the reference calculation with grid spacing $0.05n_0$ and 80 instead of 40 trial fields; the zero-field and magnetic maxima change by less than $0.001\,M_\odot$. At $\xi=20$, varying the crust join changes the FSU2R magnetic mass shift by less than $10^{-4}\,M_\odot$. At $2$, $4$ and $6n_0$, a centred difference of the energy per baryon at fixed equilibrium field reproduces the thermodynamic pressure to within $5\times10^{-4}$~MeV~fm$^{-3}$. Across the 35 calculated branches we checked 1898 finite-field states by re-equilibrating the matter at $B(1\pm10^{-4})$: the largest $|H|/B$ was $1.1\times10^{-3}$, and the local energy curvature was positive. On these branches the lower convex envelope of $\eps(n_B)$ skipped no density point, so no finite coexistence interval is resolved on the grid, although the order of the onset below the grid spacing is not fixed.

\section{Results}\label{sec:results}

The results are presented first in terms of the equilibrium magnetic field, energy, pressure and particle composition. The corresponding mass--radius relations and maximum masses are then compared, followed by the effects of species-selective magnetic moment enhancement and changes in hyperon vector repulsion.

\subsection{Magnetic energy, pressure and composition}
Figure~\ref{fig:pressure} compares states at the same baryon density for $\xi=20$. FSUGold shows the largest energy gain, about 26~MeV per baryon near the upper end of its curve, and its pressure falls by as much as 16~MeV~fm$^{-3}$. The FSU2R field reaches about $1.5\times10^{18}$~G, several times the nucleonic fields of Ref.~\cite{Diener2020}, and its pressure also falls. FSU2H develops a weaker field, at most about $8\times10^{17}$~G, and its pressure change has both signs. In NL3 the magnetic binding disappears at high density; as the binding per baryon returns toward zero, the magnetised pressure exceeds the zero-field pressure, as Eq.~\eqref{eq:dp} requires.
\fig{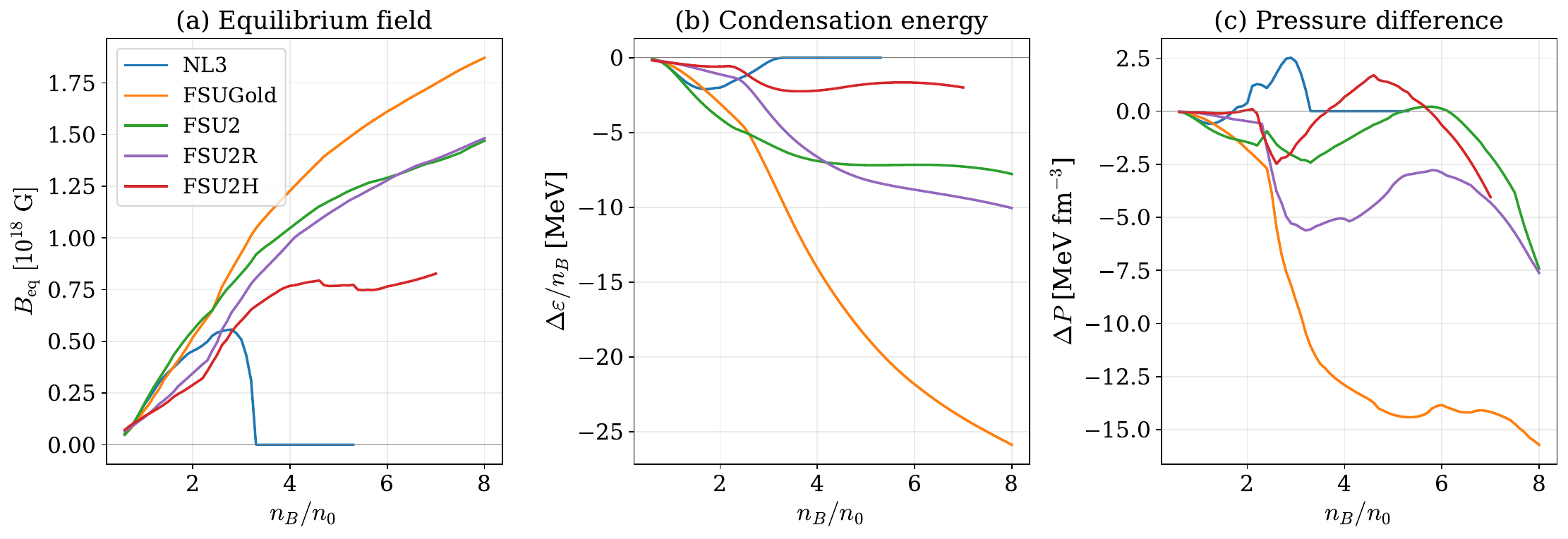}{Equilibrium field (left), change in energy per baryon (centre) and change in pressure (right) for five interactions at $\xi=20$. Each difference is relative to the zero-field hyperonic state at the same baryon density.}{fig:pressure}

Figure~\ref{fig:composition} shows the changes in the particle fractions. In FSU2R the $\Lambda$ fraction falls by up to about 0.15 of the baryon population, while the $\Sigma^-$ fraction rises by up to 0.07; in FSU2H the corresponding changes are about 0.08 and 0.05. These extrema need not occur at the same density. In NL3, $\Xi^-$ supplies much of the increase in negatively charged hyperons. The total hyperon fraction therefore changes much less than individual species fractions: the field redistributes strangeness among the hyperons rather than removing it from the core.
\fig{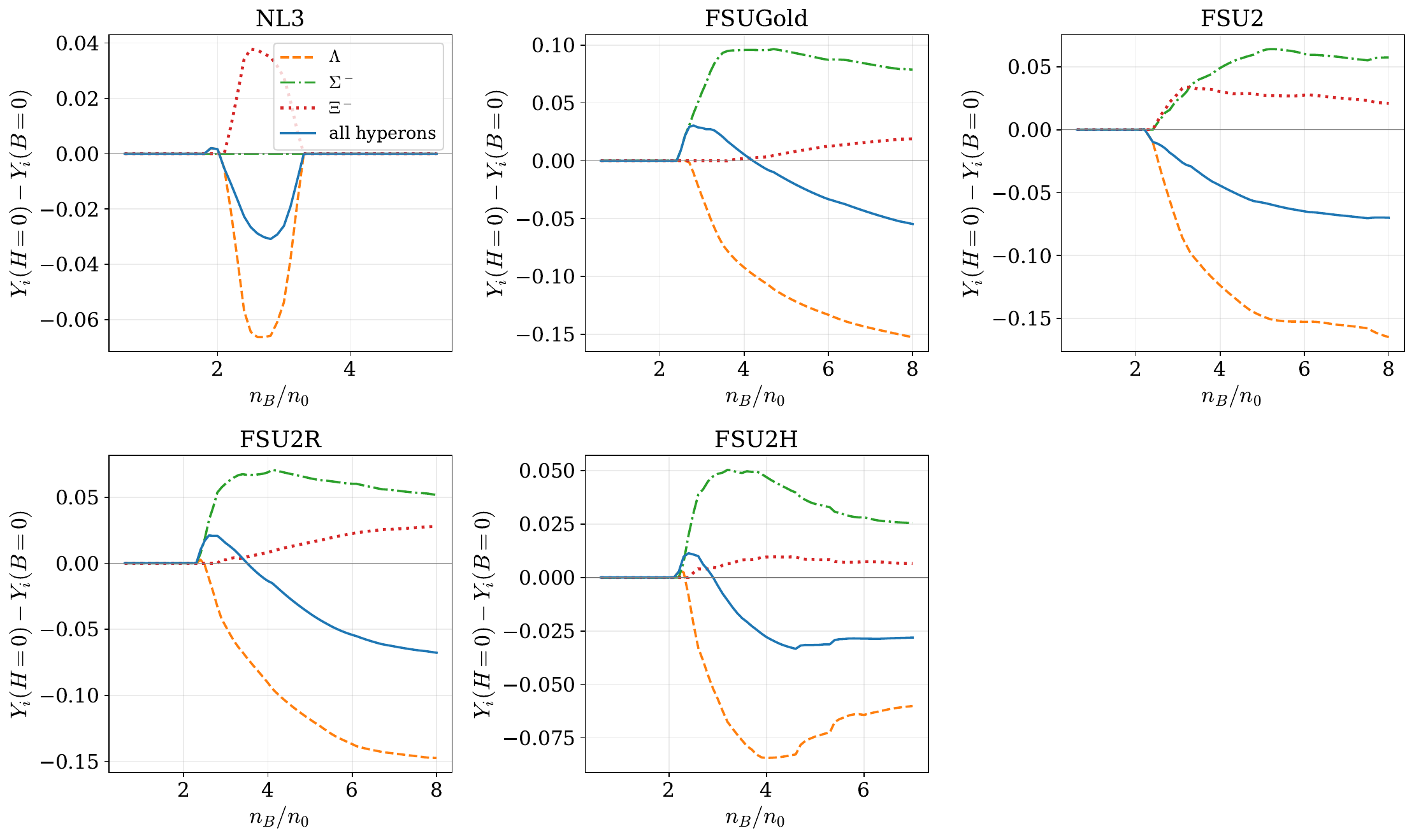}{Differences in $Y_i=n_i/n_B$ between the magnetised and zero-field hyperonic states. The solid curve sums all hyperons by number; it does not weight them by strangeness.}{fig:composition}

\subsection{Stellar support}
Figure~\ref{fig:mr} and Table~\ref{tab:mmax} show the stellar comparison. FSU2 and FSU2R exceed two solar masses with nucleons alone and fall below it with hyperons; neither recovers the loss at $\xi=20$. In FSU2 the hyperons remove $0.318\,M_\odot$ and the field removes a further $0.018\,M_\odot$ ($\mathcal R_M=-5.6\%$). In FSU2R the corresponding loss is $0.282\,M_\odot$ and the magnetic shift is $-0.042\,M_\odot$ ($\mathcal R_M=-14.9\%$). FSU2H already exceeds two solar masses with hyperons. NL3 exceeds two solar masses with hyperons, but neither hyperonic sequence reaches an interior maximum. FSUGold falls below two solar masses even with nucleons alone, and its magnetic mass is still rising at the end of the common grid. In a separate no-sea continuation to $12n_0$, with 80 trial fields per density before refinement, the sequence turns over at approximately $1.39\,M_\odot$. This extension is outside the range of the vacuum estimate and is not included in the common-grid comparisons.
\fig{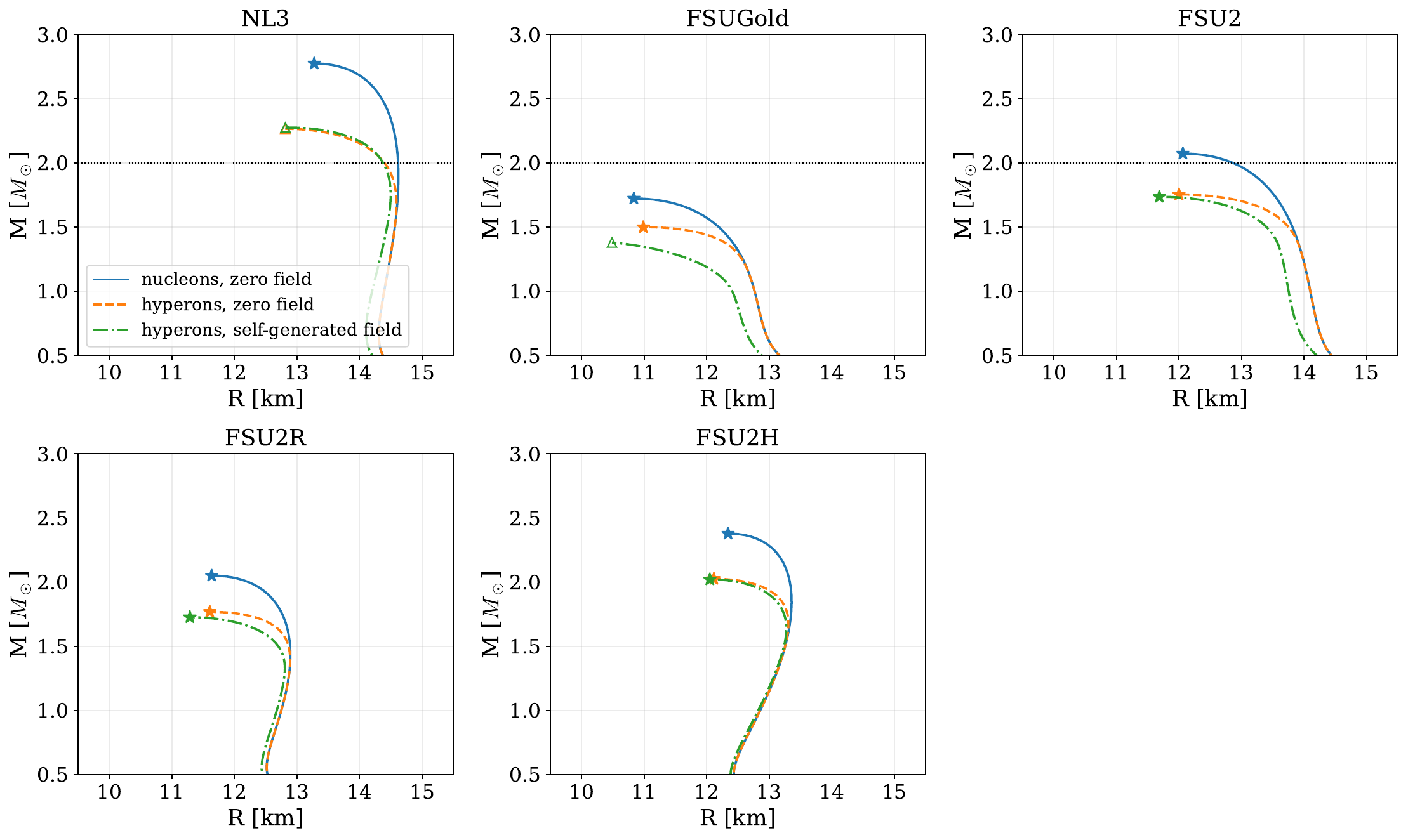}{Mass--radius relations at $\xi=20$. Filled stars mark interior mass maxima; open triangles mark the largest computed masses on sequences that are still rising. The horizontal line indicates $2\,M_\odot$.}{fig:mr}
\begin{table}[tbp]\caption{Maximum gravitational masses and magnetic shifts at $\xi=20$, in $M_\odot$. Results refer to the common core grid. A dash means the tabulated sequence does not determine the quantity. The recovery fraction uses unrounded masses.}\label{tab:mmax}\begin{ruledtabular}\begin{tabular}{lccccc}
Model & $N,0$ & $Y,0$ & $Y,F$ & $\Delta M_F$ & $\mathcal R_M$ (\%) \\ 
NL3 & 2.774 & -- & -- & -- & -- \\
FSUGold & 1.722 & 1.499 & -- & -- & -- \\
FSU2 & 2.072 & 1.754 & 1.736 & -0.018 & -5.6 \\
FSU2R & 2.051 & 1.768 & 1.726 & -0.042 & -14.9 \\
FSU2H & 2.378 & 2.025 & 2.021 & -0.004 & -1.2 \\\end{tabular}\end{ruledtabular}\end{table}

Figure~\ref{fig:support} compares pressures at equal energy density, which is the comparison relevant to stellar structure. FSU2R loses pressure over much of the core, whereas the magnetised and unmagnetised FSU2H curves lie close together. The mass curves against central density show how these differences move the peak.
\fig{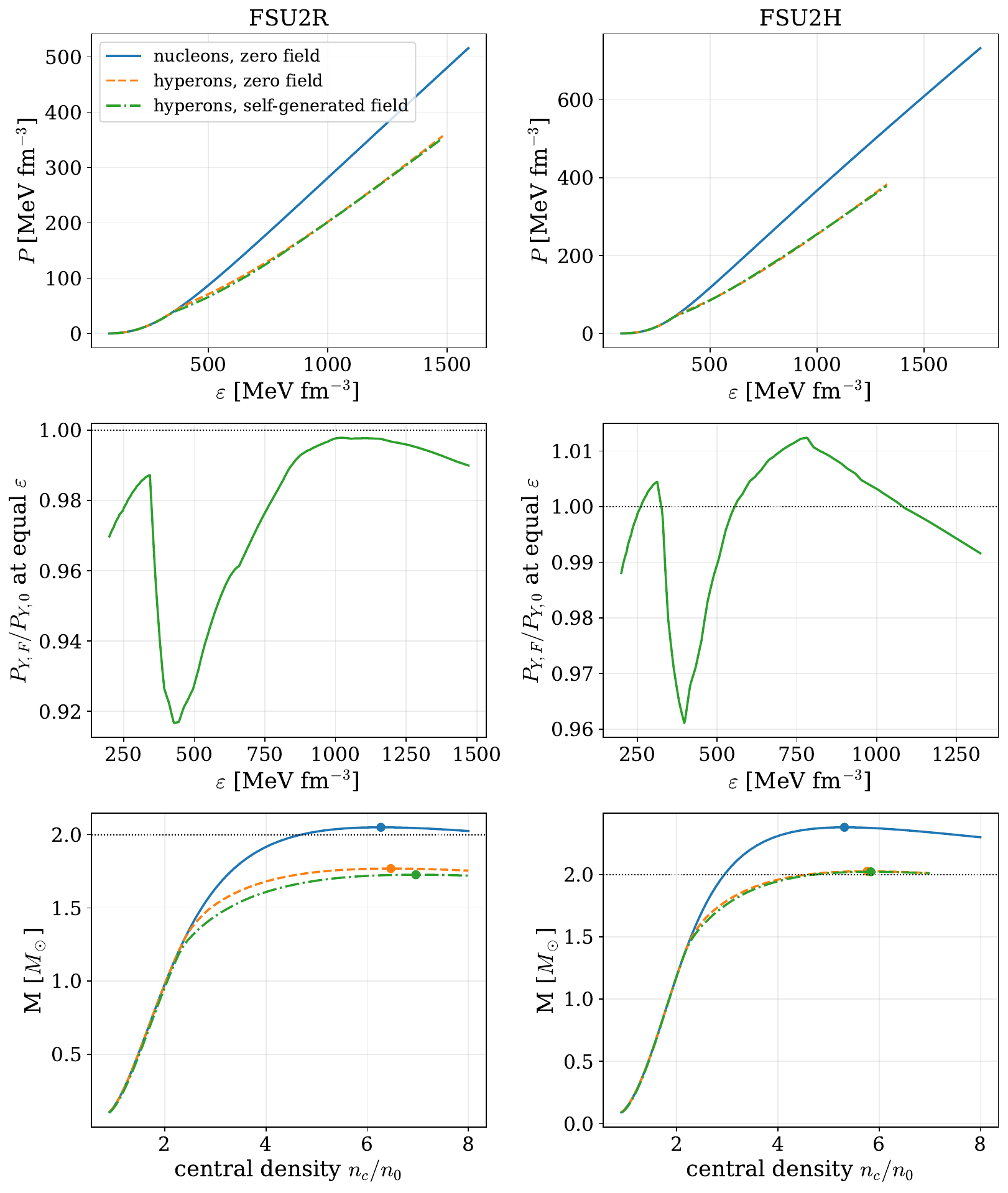}{FSU2R (left) and FSU2H (right) at $\xi=20$. Top: pressure versus energy density. Middle: ratio of magnetised to zero-field hyperonic pressure at equal energy density; unity means no change. Bottom: gravitational mass versus central baryon density. Dots mark the maxima.}{fig:support}

\subsection{Magnetic moments and hyperon repulsion}
Figure~\ref{fig:scan} compares enhancement of all baryon moments with enhancement confined to the nucleons or to the hyperons. Enhancing the nucleon moments alone increases the maximum mass more than enhancing all moments. At $\xi_N=25$ with vacuum hyperon moments, the maximum mass reaches $1.844\,M_\odot$ in FSU2 and $1.840\,M_\odot$ in FSU2R. For FSU2R this is a gain of about $0.07\,M_\odot$ against a shortfall of $0.23\,M_\odot$; whether larger nucleon enhancements would close the gap lies outside the scanned range. The hyperon-only calculation is a single test at $\xi_Y=25$.
\fig{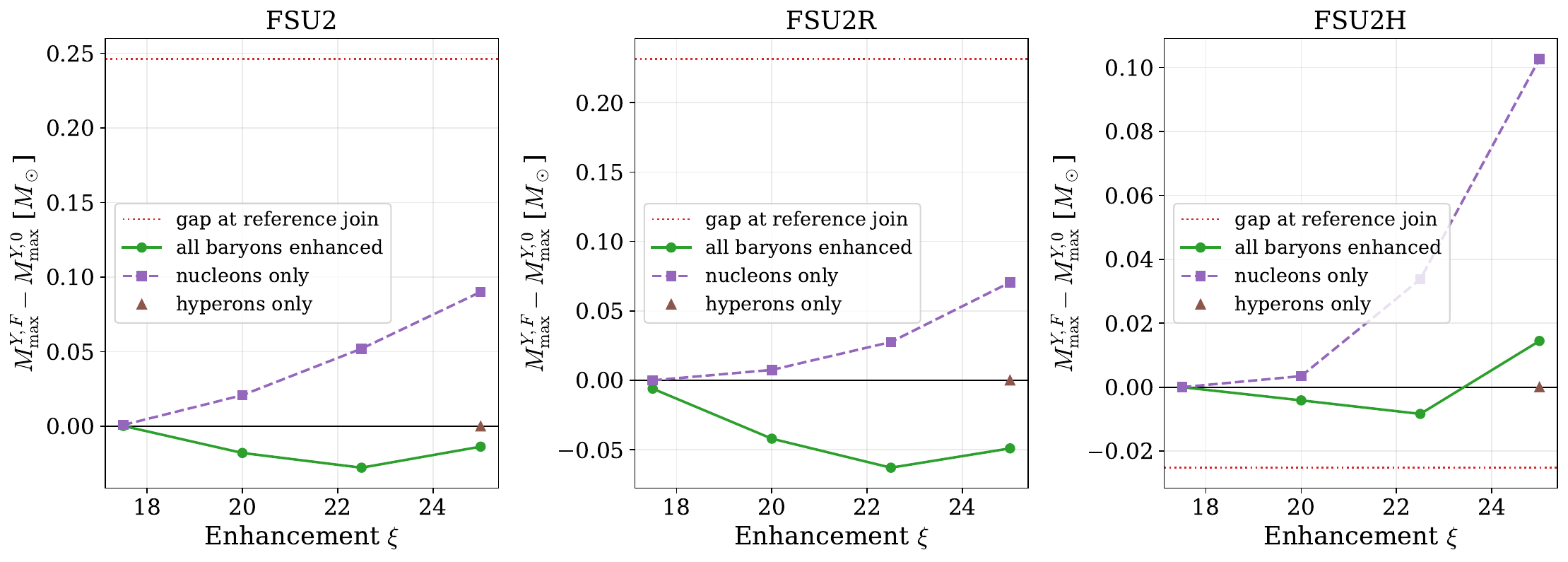}{Change in maximum mass from the zero-field hyperonic reference joined at the same density. The dotted line gives the mass missing from two solar masses at the reference join. The enhancement of species outside the indicated group is unity. Connecting lines guide the eye between calculated points.}{fig:scan}

Figure~\ref{fig:phi} separates the change due to the field (along each line) from the change due to hyperon repulsion (between lines). Removing the $\phi$ repulsion reduces the zero-field FSU2H maximum from $2.025$ to $1.822\,M_\odot$; magnetisation then leaves it at $1.822\,M_\odot$ to the precision shown.
\fig{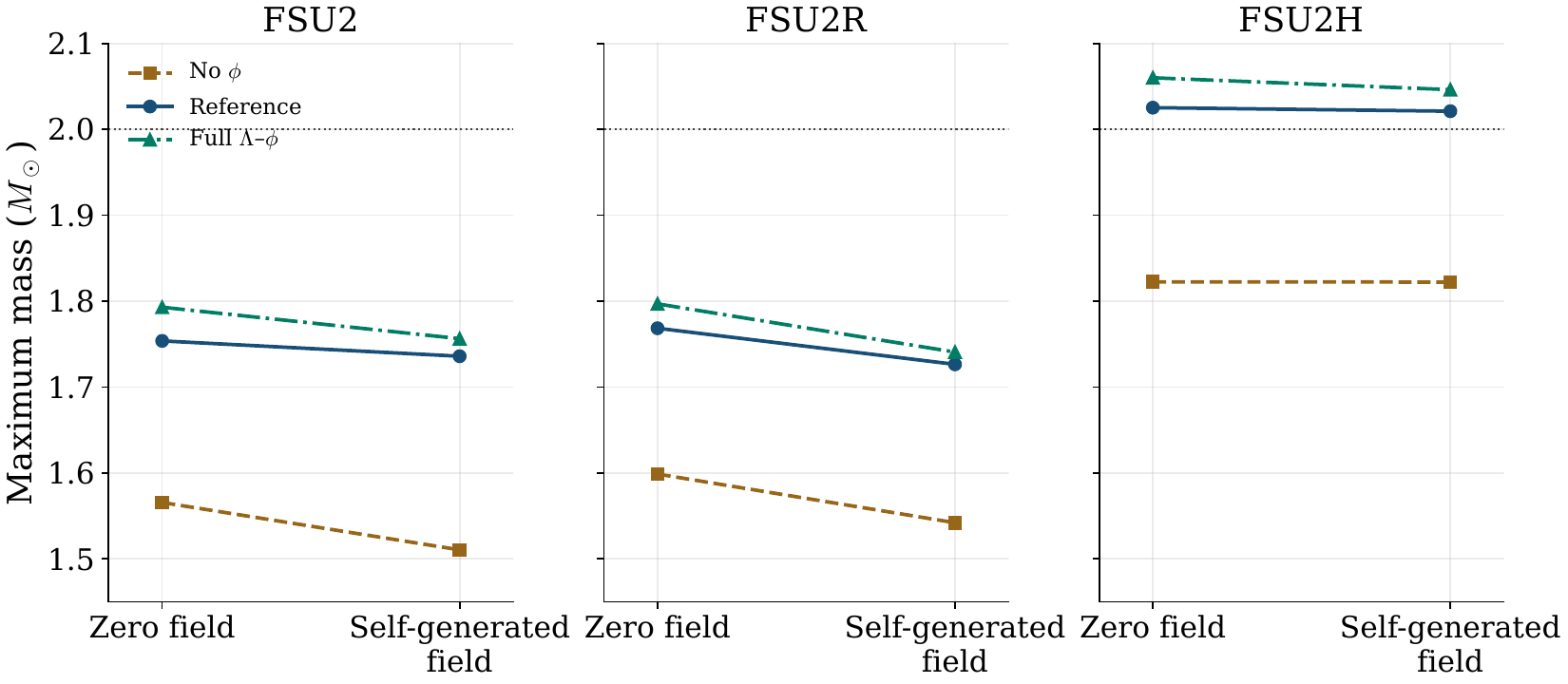}{Maximum hyperonic stellar mass at zero field and with a self-generated field at $\xi=20$. Each line connects calculations with identical strong couplings. The three choices are no $\phi$ exchange, the reference coupling, and the unreduced $\Lambda$--$\phi$ coupling. The horizontal dotted line marks $2\,M_\odot$.}{fig:phi}

\section{Discussion}\label{sec:discussion}
\subsection{Restoration of two-solar-mass support}
For a proposed solution of the hyperon puzzle the relevant test is a star that reaches two solar masses before hyperons are added but not afterwards. FSU2R meets both conditions. Its zero-field hyperonic sequence needs about $0.23\,M_\odot$ of additional support, yet at $\xi=20$ the magnetic shift is about $-0.04\,M_\odot$: the shortfall grows. FSU2 behaves in the same way. FSU2H answers a different question; its strong interaction already supports a massive hyperonic star, and magnetisation changes its maximum by only a few thousandths of a solar mass. In the one family of interactions that tests restoration, the answer is therefore negative for every prescription we tried.

Two mechanisms explain why less $\Lambda$ and a strong field do not make a heavier star. First, weak equilibrium couples charged and neutral species differently, $\mu_\Lambda=\mu_n$ whereas $\mu_{\Sigma^-}=\mu_{\Xi^-}=\mu_n+\mu_e$, so reducing one hyperon population favours another rather than removing strangeness (Fig.~\ref{fig:composition}). Second, energy minimisation fixes the sign of the condensation energy but not of its derivative per baryon, so the pressure can rise over an interval, as in NL3, while the energy falls. The maximum mass depends on the complete $P(\eps)$, not on the sign of the pressure shift at one density.

These results extend the nucleonic study of Ref.~\cite{Diener2020} in two ways. There, the EoS of interacting ferromagnetic matter was barely distinguishable from the unmagnetised EoS; here, with hyperons and stronger fields, the difference is visible in the pressure and the composition, and at the reference enhancement the maximum mass decreases in FSU2 and FSU2R. The expectation that hyperons would lower the threshold enhancement \cite{Diener2020} cannot be tested directly here, since our sampled enhancements do not locate the onset.

\subsection{Comparison with prescribed fields}
The origin of the field changes the stellar comparison. With a prescribed field, Tolos et al.\ \cite{Tolos} (their Fig.~7 and Table~2) find that the hyperonic maximum rises from $1.77$ to $1.88\,M_\odot$ for FSU2R and from $2.03$ to $2.15\,M_\odot$ for FSU2H. That field contributes an averaged magnetic pressure in addition to the response of the matter. In our calculation the field is selected by the matter, and the longitudinal and transverse pressures coincide at $H=0$; the same FSU2R interaction then loses $0.04\,M_\odot$. The increase in mass found with an imposed field therefore does not carry over to the field sustained by the same matter. Global field stresses and stellar deformation remain a separate source of support \cite{Rather}.

\subsection{Sensitivity to the moments and the hyperon couplings}\label{sec:sensitivity}
Confining the enhancement to the nucleons is the most favourable prescription we tested, yet it leaves FSU2 and FSU2R below two solar masses within $\xi_N\leq25$. The sensitivity to hyperon couplings (Fig.~\ref{fig:phi}) complements the zero-field study of Char et al.\ \cite{Char2026}, who varied the couplings of $\Lambda$ hyperons; here we keep the full octet and compare the same interaction before and after magnetisation. For FSU2H, changing the hyperon repulsion moves the maximum across two solar masses even without a field, whereas magnetisation at fixed couplings barely moves it.

We vary the magnetic moments at fixed meson couplings to isolate the effect of magnetisation. At the central densities of the most massive stars, the estimate in Sec.~\ref{sec:vac} cannot establish that the omitted vacuum contribution is small. We therefore interpret the stellar masses within the no-sea approximation used to calculate them.

\section{Conclusions}\label{sec:conclusions}
Self-consistent ferromagnetism does not solve the hyperon puzzle in the no-sea RMF models tested here. In FSU2R, hyperons lower the maximum mass from $2.05$ to $1.77\,M_\odot$. When the matter sustains its own field at the reference enhancement, the maximum falls further, to $1.73\,M_\odot$. FSU2 shows the same trend. FSU2H already supports a hyperonic star of about $2.02\,M_\odot$ without a field, and its maximum mass changes little when the matter becomes magnetised.

The field changes which hyperons populate the core. Fewer $\Lambda$ hyperons and more negatively charged hyperons can lower the energy, but the pressure depends on how that energy changes as the matter is compressed. Even where the pressure rises over part of the core, none of the moment enhancements we tested restores two-solar-mass support to a model that lost it when hyperons appeared.


\begin{thebibliography}{99}
\bibitem{Glendenning1985}
N. K. Glendenning, Astrophys. J. \textbf{293}, 470 (1985),
\href{https://doi.org/10.1086/163253}{doi:10.1086/163253}.
\bibitem{Fonseca}
E. Fonseca et al., Astrophys. J. Lett. \textbf{915}, L12 (2021),
\href{https://doi.org/10.3847/2041-8213/ac03b8}{doi:10.3847/2041-8213/ac03b8}.
\bibitem{TolosFabbietti2020}
L. Tolos and L. Fabbietti, Prog. Part. Nucl. Phys. \textbf{112}, 103770 (2020),
\href{https://doi.org/10.1016/j.ppnp.2020.103770}{doi:10.1016/j.ppnp.2020.103770}.
\bibitem{Burgio2021}
G. F. Burgio, H.-J. Schulze, I. Vida\~na, and J.-B. Wei,
Prog. Part. Nucl. Phys. \textbf{120}, 103879 (2021),
\href{https://doi.org/10.1016/j.ppnp.2021.103879}{doi:10.1016/j.ppnp.2021.103879}.
\bibitem{Char2026}
P. Char, C. Mondal, T. Alezraa, F. Gulminelli, and M. Oertel,
Phys. Rev. D \textbf{114}, 103043 (2026),
\href{https://doi.org/10.1103/gmxq-7trb}{doi:10.1103/gmxq-7trb}.
\bibitem{Weissenborn2012b}
S. Weissenborn, D. Chatterjee, and J. Schaffner-Bielich,
Phys. Rev. C \textbf{85}, 065802 (2012),
\href{https://doi.org/10.1103/PhysRevC.85.065802}{doi:10.1103/PhysRevC.85.065802};
Phys. Rev. C \textbf{90}, 019904(E) (2014).
\bibitem{Tolos}
L. Tolos, M. Centelles, and A. Ramos, Astrophys. J. \textbf{834}, 3 (2017),
\href{https://doi.org/10.3847/1538-4357/834/1/3}{doi:10.3847/1538-4357/834/1/3}.
\bibitem{Bonanno2012}
L. Bonanno and A. Sedrakian, Astron. Astrophys. \textbf{539}, A16 (2012),
\href{https://doi.org/10.1051/0004-6361/201117832}{doi:10.1051/0004-6361/201117832}.
\bibitem{Masuda2013}
K. Masuda, T. Hatsuda, and T. Takatsuka, Astrophys. J. \textbf{764}, 12 (2013),
\href{https://doi.org/10.1088/0004-637X/764/1/12}{doi:10.1088/0004-637X/764/1/12}.
\bibitem{Drago2014}
A. Drago, A. Lavagno, G. Pagliara, and D. Pigato,
Phys. Rev. C \textbf{90}, 065809 (2014),
\href{https://doi.org/10.1103/PhysRevC.90.065809}{doi:10.1103/PhysRevC.90.065809}.
\bibitem{LaiShapiro1991}
D. Lai and S. L. Shapiro, Astrophys. J. \textbf{383}, 745 (1991),
\href{https://doi.org/10.1086/170831}{doi:10.1086/170831}.
\bibitem{Broderick}
A. Broderick, M. Prakash, and J. M. Lattimer,
Astrophys. J. \textbf{537}, 351 (2000),
\href{https://doi.org/10.1086/309010}{doi:10.1086/309010}.
\bibitem{Broderick2002}
A. E. Broderick, M. Prakash, and J. M. Lattimer,
Phys. Lett. B \textbf{531}, 167 (2002),
\href{https://doi.org/10.1016/S0370-2693(01)01514-3}{doi:10.1016/S0370-2693(01)01514-3}.
\bibitem{Ryu}
C. Y. Ryu, K. S. Kim, and M.-K. Cheoun,
Phys. Rev. C \textbf{82}, 025804 (2010),
\href{https://doi.org/10.1103/PhysRevC.82.025804}{doi:10.1103/PhysRevC.82.025804}.
\bibitem{Dexheimer2012}
V. Dexheimer, R. Negreiros, and S. Schramm,
Eur. Phys. J. A \textbf{48}, 189 (2012),
\href{https://doi.org/10.1140/epja/i2012-12189-y}{doi:10.1140/epja/i2012-12189-y}.
\bibitem{Rather}
I. A. Rather, U. Rahaman, V. Dexheimer, A. A. Usmani, and S. K. Patra,
Astrophys. J. \textbf{917}, 46 (2021),
\href{https://doi.org/10.3847/1538-4357/ac09f7}{doi:10.3847/1538-4357/ac09f7}.
\bibitem{German2026}W. German, T. Mello, J. P. W. Diener, and G. C. Hillhouse,
Effects of strong magnetic fields on the equation of state and mass-radius structure of hyperonic neutron-star matter with anomalous magnetic moments, \href{https://arxiv.org/abs/2609.02441}{arXiv:2609.02441 [nucl-th]} (2026).
\bibitem{Diener2020}
J. P. W. Diener and F. G. Scholtz, Phys. Rev. C \textbf{102}, 055805 (2020),
\href{https://doi.org/10.1103/PhysRevC.102.055805}{doi:10.1103/PhysRevC.102.055805}.
\bibitem{Fantoni2001}
S. Fantoni, A. Sarsa, and K. E. Schmidt,
Phys. Rev. Lett. \textbf{87}, 181101 (2001),
\href{https://doi.org/10.1103/PhysRevLett.87.181101}{doi:10.1103/PhysRevLett.87.181101}.
\bibitem{VidanaPollsRamos2002}
I. Vida\~na, A. Polls, and A. Ramos,
Phys. Rev. C \textbf{65}, 035804 (2002),
\href{https://doi.org/10.1103/PhysRevC.65.035804}{doi:10.1103/PhysRevC.65.035804}.
\bibitem{Tews2020}
I. Tews and A. Schwenk, Astrophys. J. \textbf{892}, 14 (2020),
\href{https://doi.org/10.3847/1538-4357/ab7232}{doi:10.3847/1538-4357/ab7232}.
\bibitem{DienerVac2020}
J. P. W. Diener and F. G. Scholtz, Phys. Rev. C \textbf{101}, 035808 (2020),
\href{https://doi.org/10.1103/PhysRevC.101.035808}{doi:10.1103/PhysRevC.101.035808}.
\bibitem{NL3}
G. A. Lalazissis, J. K\"onig, and P. Ring,
Phys. Rev. C \textbf{55}, 540 (1997),
\href{https://doi.org/10.1103/PhysRevC.55.540}{doi:10.1103/PhysRevC.55.540}.
\bibitem{FSU}
B. G. Todd-Rutel and J. Piekarewicz,
Phys. Rev. Lett. \textbf{95}, 122501 (2005),
\href{https://doi.org/10.1103/PhysRevLett.95.122501}{doi:10.1103/PhysRevLett.95.122501}.
\bibitem{FSU2}
W.-C. Chen and J. Piekarewicz,
Phys. Rev. C \textbf{90}, 044305 (2014),
\href{https://doi.org/10.1103/PhysRevC.90.044305}{doi:10.1103/PhysRevC.90.044305}.
\bibitem{Serot}
B. D. Serot and J. D. Walecka,
Int. J. Mod. Phys. E \textbf{6}, 515 (1997),
\href{https://doi.org/10.1142/S0218301397000299}{doi:10.1142/S0218301397000299}.
\bibitem{PDG}
S. Navas et al. (Particle Data Group), Phys. Rev. D \textbf{110}, 030001 (2024),
\href{https://doi.org/10.1103/PhysRevD.110.030001}{doi:10.1103/PhysRevD.110.030001}.
\bibitem{Blandford1982}
R. D. Blandford and L. Hernquist, J. Phys. C \textbf{15}, 6233 (1982).
\bibitem{Sharma}
B. K. Sharma, M. Centelles, X. Vi\~nas, M. Baldo, and G. F. Burgio,
Astron. Astrophys. \textbf{584}, A103 (2015),
\href{https://doi.org/10.1051/0004-6361/201526642}{doi:10.1051/0004-6361/201526642}.
\bibitem{Tolman}
R. C. Tolman, Phys. Rev. \textbf{55}, 364 (1939),
\href{https://doi.org/10.1103/PhysRev.55.364}{doi:10.1103/PhysRev.55.364}.
\bibitem{OV}
J. R. Oppenheimer and G. M. Volkoff, Phys. Rev. \textbf{55}, 374 (1939),
\href{https://doi.org/10.1103/PhysRev.55.374}{doi:10.1103/PhysRev.55.374}.
\end{thebibliography}
\end{document}